# A field-induced candidate excitonic phase hosting interlayer quantum oscillations in $ZrTe_5$

Zezhi Wang[1,2], Dong Xing[1,2], Yifan Chen[3], Mingzheng Wang[4], Yakun Yuan[4], Jinglei Zhang[3†], Ming Yang[5†], Junfeng Wang[5] and Cheng-Long Zhang[1†]

*[1]Beijing National Laboratory for Condensed Matter Physics, Institute of Physics, Chinese Academy of Sciences, Beijing 100190, China*

*[2]School of Physical Sciences, University of Chinese Academy of Sciences, Beijing 100049, China*

*[3]High Magnetic Field Laboratory, HFIPS, Chinese Academy of Sciences, Hefei 230031, China*

*[4]Future Material Innovation Center, School of Materials Science and Engineering, and Zhangjiang Institute for Advanced Study, Shanghai Jiao Tong University, Shanghai 200240, China.*

*[5]Wuhan National High Magnetic Field Center and School of Physics, Huazhong University of Science and Technology, Wuhan 430074, China*

[†]Corresponding authors: ming_yang@hust.edu.cn; zhangjinglei@hmfl.ac.cn; chenglong.zhang@iphy.ac.cn

**Nearly stoichiometric $ZrTe_5$, with exceptionally low carrier density, is a narrow-gap semiconductor near a topological phase transition. The three-dimensional quantum Hall effect in $ZrTe_5$ has been linked to a field-induced instability involving out-of-plane modulation. Signatures of such instabilities, including density waves and excitonic insulating states, have been reported based on nonlinear and thermally activated behaviors by conventional transport measurements. Here, by interlayer transport measurements, we report a field-induced interlayer insulating phase in $ZrTe_5$ which hosts quantum oscillations. Under a magnetic field, $ZrTe_5$ becomes insulating along the interlayer direction below ~20 K, accompanied by Landau band reentrant behaviors. In this insulating phase, nonlinear interlayer transport suggests that a field-induced excitonic instability opens a gap at the crossings of inverted Landau bands. Remarkably, the interlayer magnetoresistance exhibits pronounced quantum oscillations distinct from those observed in in-plane transport. The amplitudes of oscillations deviate from the Lifshitz–Kosevich formula and show thermally activated behavior at low temperatures, indicating the oscillations arise from field-induced modulations of the excitonic gap. Our study reveals a candidate field-induced excitonic phase hosting interlayer quantum oscillations, providing further clues for understanding the exotic transport in $ZrTe_5$. These findings also offer a new platform for investigating quantum oscillations in insulators.**

Zirconium pentatelluride, in the stoichiometric limit, is a narrow-gap semiconductor with an ultra-low carrier density, which has recently attracted attention due to its predicted topological properties[1]. One prominent experiment is the discovery of the three-dimensional (3D) quantum Hall effect, which is related to the formation of out-of-plane modulations[2]. These out-of-plane modulations have previously been evidenced by pulsed-field and nonlinear measurements, and the formation of density waves is therefore proposed[2-4]. Recent experiments uncover further evidence of field-induced instability, such as fractional dips in commensurability resonance[5] and a possible spin-triplet excitonic insulator[6]. To date, field-induced instabilities in $ZrTe_5$ remain poorly understood. Understanding the nature of this field-induced instability is essential to clarify how the out-of-plane electronic structure of $ZrTe_5$ evolves under a magnetic field, which is important not only for elucidating the 3D quantum Hall effect but also for engineering a potential correlated topological phase. Are there any new probes to detect it? Are there new properties related to the field-induced instability in $ZrTe_5$?

To address these two questions, we focus on electrical transport measurements using a special probe, that is, interlayer transport. In this letter, in $ZrTe_5$, we report a field-induced interlayer insulating phase in the quantum limit, and observe quantum oscillations (QOs) within this phase. $ZrTe_5$ undergoes sequential Landau band (LB) inversions in the quantum limit, where an excitonic insulating phase is evidenced via interlayer nonlinear transport at low temperatures. Interlayer QOs exhibit anomalous temperature dependence that violates the Lifshitz-Kosevich (L-K) formula yet is governed by thermal activation at low temperatures. Activation-gap fittings indicate that QOs arise from field-induced modulations of the excitonic gap, suggesting that their appearance is a characteristic of the excitonic insulating phase.

The structure of 3D $ZrTe_5$ can be viewed as a hierarchical framework that spans all three dimensions. As shown in Fig. 1**a**, the building blocks are 1-dimensional (1D) trigonal-prismatic $ZrTe_3$ chains running along the ***a***-axis. The Te atoms within a $ZrTe_3$ unit are classified into apical ($Te_a$) and dimer ($Te_d$), depending on their positions. These chains are interconnected by additional Te atoms called zigzag Te ($Te_z$), forming a 2D wavy $Te_z$-$Te_a$ network, on which glide-mirrored $ZrTe_3$ units are embedded. These 2D layers are glued by the weak van der Waals force to form a bulk $ZrTe_5$ crystal. Therefore, the 3D $ZrTe_5$ crystal is highly anisotropic with a peculiar interlayer structure as shown by the high-angle angular dark-field (HAADF) scanning transmission electron microscope (STEM) image (Fig. 1**b**). Figure 1**c** illustrates the semiconducting $ZrTe_5$, grown by the flux method[7-10], as a specific weak topological insulator (WTI)[11-14]. The in-plane energy dispersion of $ZrTe_5$ exhibits spin splitting due to inversion symmetry breaking[7,10], which further flattens the band extrema. The WTI states, treated as stacking of the quantum spin Hall layers, possess a dark top surface and specific side-surface states with quasi-1D channels, due to the highly irregular side-surface terminations[14]. This anisotropy in surface states is directly related to interlayer transport, the main focus of this report. The in-plane temperature-dependent resistivity saturates at low temperatures, a typical behavior of topological insulators, indicating a dominant contribution from side surface states. Two bulk gaps are extracted from the activation fittings (see Fig. S1 and Section I of the SI).

We now turn to measurements of the interlayer transport. In Figs. 1**d** and 1**e**, the interlayer resistance curves exhibit steep upturns below ~20 K at fixed magnetic fields, whereas this behavior is absent in the in-plane resistivity, possibly due to the presence of quasi-1D edge states on the side surfaces (see Fig. S1 and Section I of the SI). The sudden appearance of an insulating phase along the interlayer direction indicates the onset of field-induced electronic instability (see Fig. S2 of the SI for more details revealed by temperature-dependent interlayer magnetoresistance). We then carried out differential resistance measurements to investigate the nature of this insulating phase. The nonlinear transport was performed with careful cross-checks to address current-induced Joule heating issues (See Fig. S3 of the SI and related discussion in Section II for details). As shown in Figs. 2**a**-2**c**, differential interlayer resistance strongly depends on temperature, biased dc current, and magnetic field. However, no nonlinear effect is observed along the in-plane direction (Fig. S4 of the SI). In Fig. 2**a**, onsets of the nonlinear effect (yellow-highlighted line), defined as 90% of the zero-bias current resistance, exhibit a clear V-like shape. Therefore, the threshold electric fields are field-dependent. We extract the thermal activation gaps from the interlayer $R(T)$ curves and plot them alongside the threshold electric fields, as shown in Figs. 2**d** and 2**e**. The two quantities exhibit coincident field dependence. The temperature dependence of the renormalized differential resistance (Fig. 2**f**) shows a critical temperature $T_{onset}^{nonlinear}$ that coincides with the onset temperature of the interlayer insulating phase, further supporting the connection between nonlinear transport and the insulating phase.

To understand the observed field-induced instability in interlayer transport, we now turn to effects of the magnetic field on the band structures. $ZrTe_5$ exhibits unusual band dynamics of the in-plane dispersions in a magnetic field, known as reentrant behavior of LBs due to the dominant Zeeman coupling[7,15,16]. Therefore, the interlayer-dispersed LBs, which are closely coupled to the in-plane ones, should be examined under scrutiny. As shown in Fig. 2**g**, the band structure along the interlayer direction $\boldsymbol{k}_z$ is dominated by parabolic dispersions[17]. We first turn on the Zeeman energy, which causes the crossing of spin-down conduction and spin-up valence bands, exhibiting similarities to the excitonic instability of graphite in high magnetic fields[18,19]. The crossings can be gapped out by excitonic instability arising from Coulomb interactions, if present.

To investigate the possibility of a field-induced excitonic insulator phase, we now estimate the binding energy and check whether this energy scale aligns with the results from the nonlinear measurements. A weakly interacting exciton system can be described by a simple hydrogen model[20]. The Bohr radius, $a_{\mathrm{B}}^* = \frac{4\pi\varepsilon_r\varepsilon_0\hbar^2}{\mu^* e^2}$, is roughly estimated to be the spatial scale of excitons, where $\mu^*$ is the reduced effective mass defined as $\frac{1}{\mu^*} = \frac{1}{m_h} + \frac{1}{m_e}$, $\varepsilon_r$ is the dielectric constant, $\varepsilon_0$ is the vacuum permittivity, $\hbar$ is the reduced Planck constant, $m_{e,h}$ is the effective mass of electron and hole, and $e$ is the electron charge. By using $\mu^* = 1/2(m_a m_b m_c)^{1/3} = 0.006 \sim 0.02\ m_0$ and $\varepsilon_r \sim 400$[7,21], $a_{\mathrm{B}}^*$ is estimated to be 1-3 $\mu$m (see Fig. S5 of the SI and related discussion in Section III). The dissociation (or ionization) energy of an exciton pair is defined as the energy drop across the spatial scale $a_B^*$. Due to a huge $a_B^*$ embedded in a large dielectric background, the threshold electric field ~1 V/cm corresponds to 0.1~0.3 meV (Fig. 2**e**), which is roughly consistent with the excitonic gap derived from activation fittings. We note that $a_B^*$ will be highly anisotropic in high magnetic fields with different length scales for the in-plane and interlayer components, respectively. Therefore, the dissociation energy mentioned above is a rough estimation. We noticed that a possible spin-triplet excitonic insulating phase has been reported in $HfTe_5$, however, the interlayer transport exhibits metallic behavior with strong negative magnetoresistance, which differs from the data presented here[6].

With further turning on the cyclotron energy, bands turn into LBs which produce QOs within the excitonic insulating phase (Fig. 2**g**). We therefore investigate the evidenced excitonic insulating phase in high fields up to ~30 T (steady magnet) and ~60 T (pulsed magnet), respectively. Figures 3**a** and 3**b** show interlayer magnetoresistance up to ~60 T, which exhibits giant oscillatory behavior below 20 K (see Fig. S6 of the SI for details of data processing). On the other hand, we carried out in-plane ($\rho_{xx}$) and high-resolution interlayer magnetoresistance ($R_{zz}$) measurements (Figs. 3**c** and 3**d**) in pulsed (60 T) and steady (30 T) magnets, respectively. We find that $\rho_{xx}$ exhibits no obvious temperature dependence which reconciles with the remnant metallic phase contributed by side edge channels, and the QOs in $\rho_{xx}$ exhibit no abrupt changes in position and amplitude as temperature is lowered. Instead, $R_{zz}$ shows two peculiar features in contrast to $\rho_{xx}$: 1. the QOs extracted from the 20 K curve (black squares in Fig. 3**d**) coincide with those in $\rho_{xx}$, indicating the same origin. 2. sudden QOs peaks and valleys appear below 20 K, with positions inconsistent with those in $\rho_{xx}$ and high-temperature (above 20 K) $R_{zz}$. These features were reproduced in another sample measured in a 60 T pulse magnet (Fig. S7 of the SI). Therefore, these giant QOs appear exclusively in the interlayer magnetoresistance channel. The contrast between in-plane and interlayer QOs confirms that a new type of QOs develops within the magnetic-field-induced excitonic insulating phase. In Fig. 3**e**, we then subtracted the background from the raw data, revealing several valleys and peaks (see details in Fig. S8 of the SI). Figure 3**b** also shows a clear spike (8 K-20 K) around 55 T, indicating another peak beyond 55 T. With five peaks and valleys, the raw data cannot be simply interpreted as a field-induced phase transition. In Fig. 4**a**, the normalized amplitudes of the interlayer QOs ($R_{zz}$ / $R_{zz0}$) increase initially with decreasing temperature, following a trend described by the conventional L-K formula (light-green fitted curves). However, the amplitudes of the QOs quickly diminish below 5 K, violating the L-K formula but following thermally activated behavior (light-yellow fitted curves). Following the analysis of the temperature dependence of the amplitudes of QOs and their relation to the high-temperature QOs further excludes the possibility of multiple phase transitions within the excitonic insulating phase.

QOs are directly related to the density of states near the Fermi surface, the appearance of QOs in insulators[22-30] is therefore unexpected. After the discovery of QOs in $SmB_6$, a list of theoretical proposals emerged, including exotic neutral excitations and so on[31-37]. A special mechanism based on an inverted topological band structure, which does not require an interacting picture, is proposed[31,32]. In that model, the periodic narrowing of the hybridization gap by fields gives rise to oscillations in the insulating states. Similarly, the excitonic gap of $ZrTe_5$ can also be periodically modulated by a magnetic field. We then adopt a modified L-K formula $ce^{-\frac{\Delta_{ex;QO}}{T}-bT}$, where $\Delta_{ex;QO}$ is the activation energy and $b$ is the thermal damping coefficient[32], to fit the data. As shown in Fig. 4**c**, amplitudes of QOs can be fitted by this formula over the entire temperature range (dashed lines). The activation gaps fitted by the modified formula are comparable to those obtained from the temperature-dependent resistivity measurements (Fig. 4**b**), indicating the same origin (see Fig. S9 and S10 of the SI for details). The field-induced modulations of the excitonic gap correspond to the characteristic fields B2, B3, and B4 of the interlayer QOs (Fig. 3**e**). This correspondence indicates the interlayer QOs arises from field-induced gap modulations, further supporting the excitonic insulating phase. These field-induced modulations are schematically shown by the evolution of LBs along $\boldsymbol{k}_z$ in magnetic fields (Fig. 4**c**), where sequential reentrant LBs periodically modulate the excitonic gap.

In conclusion, $ZrTe_5$ exhibits signatures of a field-induced excitonic insulating phase, also evidenced by the QOs we observe. The QOs arise from field-induced modulation of the excitonic gap. These observations provide further experimental evidence for the field-induced instability along the out-of-plane direction in $ZrTe_5$ and offer a new platform for investigating QOs in excitonic insulators.

# Methods

## Crystal growth and sample preparation

Single crystals of $ZrTe_5$ were synthesized using the previously reported Te-flux method[7]. Briefly, Zr (Alfa, 99.95%) and Te (99.9999%) were mixed in a 1:300 molar ratio, sealed in a quartz tube, and moved to a box furnace. The mixture was heated to 900 °C, and stayed at that temperature for 2 days. Then, the temperature was lowered to 660 °C over 7 hours, and slowly cooled to 460 °C over 200 hours. The $ZrTe_5$ crystals were separated from the flux by centrifuging the ampoule.

Samples for interlayer measurement were exfoliated and side-cut to avoid Te-flux contamination. To ensure measurement accuracy, we deposited 140 nm Au on both the top and bottom surfaces using a homemade Corbino-shaped mask. As shown in the Inset of Fig. 1**d**, the central electrodes are for voltage measurement, while the outer electrodes are the current electrodes.

## FIB sample preparation and aberration-corrected STEM imaging

Cross-sectional lamellae of $ZrTe_5$ were prepared using a focused ion beam lift-out procedure on a Thermo Fisher Scientific Helios 5 CX FIB system. To minimize surface damage during FIB processing, a protective W layer was first deposited by electron-beam-induced deposition, followed by ion-beam-induced W deposition. The lamellae were initially thinned at an accelerating voltage of 30 kV, followed by further milling at 16 kV. Final low-voltage cleaning was performed at 5 kV and 2 kV to reduce surface amorphization and Ga-ion-induced damage.

Atomic-resolution high-angle annular dark-field scanning transmission electron microscopy (HAADF-STEM) imaging was performed using a probe-aberration-corrected Thermo Fisher Scientific Spectra 300 microscope operated at 300 kV. The images were acquired with the electron beam parallel to the crystallographic $\boldsymbol{a}$ axis of $ZrTe_5$. A probe convergence semi-angle of 28.7 mrad and a HAADF detector collection angle range of 120–200 mrad were used at a camera length of 115 mm. The images were recorded at a nominal magnification of 7.2 Mx with an image size of 1024 × 1024 pixels, corresponding to a calibrated pixel size of 13.53 pm. The probe current was approximately 8 pA, and the dwell time was 1.00 μs per pixel. No visible beam-induced damage was observed over the course of the data acquisition. Three consecutive HAADF-STEM images were acquired and aligned for drift correction. The final HAADF-STEM images were denoised with a radial Wiener filter followed by a Gaussian filter before subsequent quantitative analysis.

## Transport measurements

Electrical transport measurements up to 9 T were performed using a Quantum Design Physical Property Measurement System (PPMS–9 T). Resistance was measured using SR830 lock-in amplifiers at frequencies of 13.333 Hz or 17.777 Hz. Differential voltage was directly monitored by lock-in amplifiers via a dc+ac method, where a dc bias current was supplied by a Keithley 6221 current source and a small ac excitation was superimposed by the SR830 lock-in amplifier. High-field measurements up to 35 T were performed in a water-cooled magnet at the Chinese High Magnetic Field Laboratory (CHMFL) in Hefei. High-field measurements up to 60 T were performed at the Wuhan National High Magnetic Field Center (WHMFC). A Digital lock-in technique was employed with $f = 100$ kHz and $i = 0.2$ mA by using a non-destructive pulse magnet with a pulsed duration of 150 ms. We measured resistance using a standard 4-probe method. Measurements with both positive and negative field polarities were performed to check the effects of contact asymmetries.

**Data availability** The data generated in this study are provided in the Source Data file. Additional data related to the current study are available from the corresponding author upon request. Source data are provided with this paper.

**Acknowledgments** C.-L. Zhang was supported by the National Key R&D Program of China (Grant No. 2024YFA1611102; Grant No. 2023YFA1407400), Beijing Natural Science Foundation (Z250005), and a start-up grant from the Institute of Physics, Chinese Academy of Sciences. J. Zhang was supported by the National Key R&D Program of the MOST of China (Grants No. 2022YFA1602602) and the National Natural Science Foundation of China (Grants No. 12474053). Y. Yuan was supported by the National Natural Science Foundation of China (52372118) and the LUI Che Woo Talent Development Fund (LCW-ZIAS-2026B08). A portion of this work was carried out at the Synergetic Extreme Condition User Facility (SECUF).

**Author contributions** C.-L.Z. conceived and supervised the project. Z.W., D.X., Y.C. performed all the electrical transport experiments with the help from J.Z., M.Y. J.W. and C.-L.Z.; M.W. and Y. Y. did the FIB sample preparation and STEM characterizations; D.X., Z.W. and C.-L.Z. grew the single crystals; Z.W. and C.-L.Z. analyzed the data. C.-L.Z. and Z.W. wrote the paper with input from all other authors.

**Competing interests** The authors declare no competing interests.

# Figures

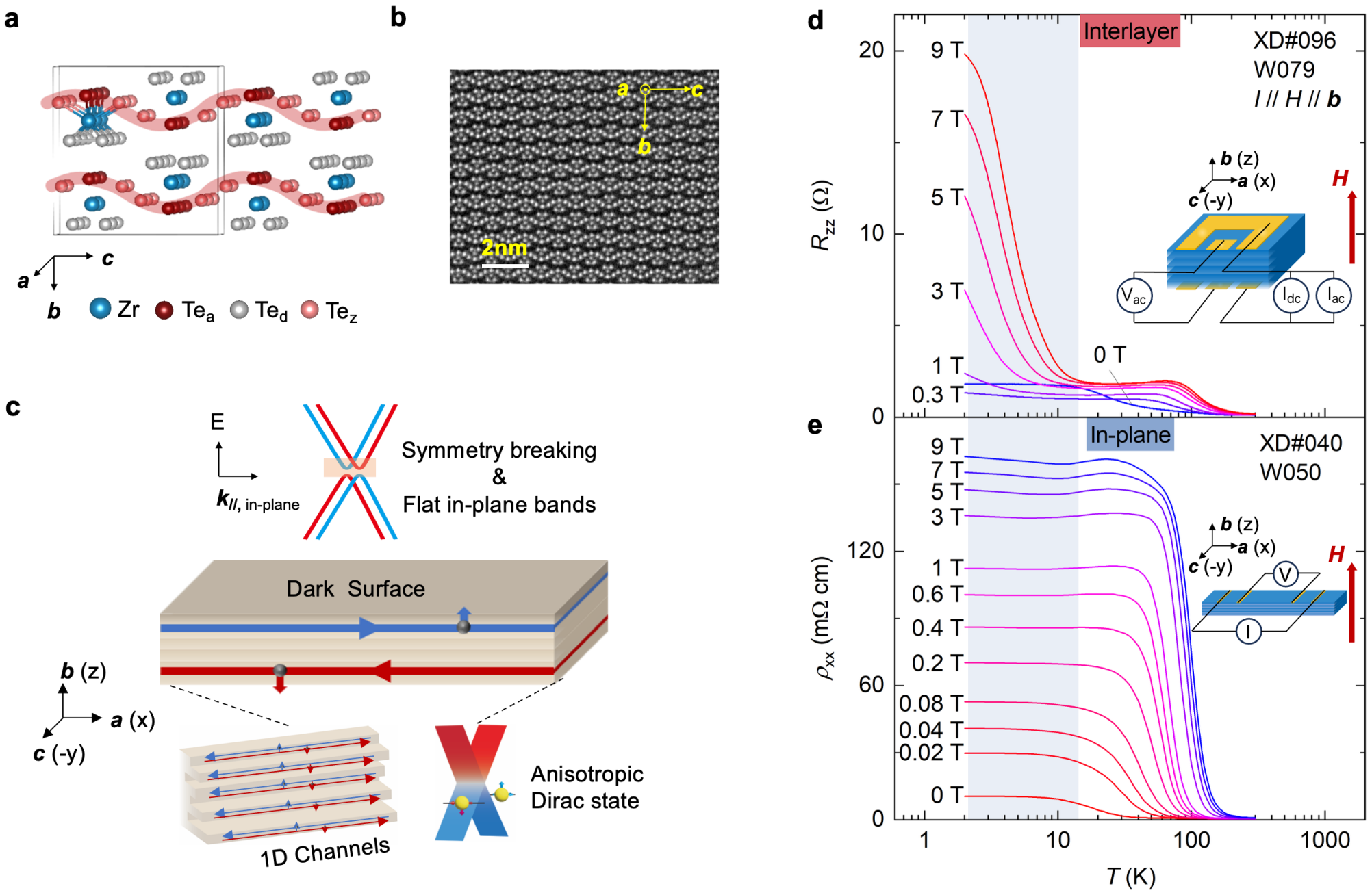

Fig. 1| **Anisotropic electronic states and emergence of field-induced interlayer insulating phase in the WTI phase of $ZrTe_5$. a,** Interlayer crystal structures of $ZrTe_5$. **b,** An atom-resolved HAADF-STEM image of the ***bc*** plane structure. **c,** Schematic illustrations of the in-plane electronic state of the WTI state of $ZrTe_5$. The bulk in-plane band dispersion suffers from inversion symmetry breakings, the WTI state develops quasi-1D edge states on the side surface and a dark top surface. **d & e,** Interlayer and in-plane resistance versus temperature at different magnetic fields. Insets are schematic illustrations of measurement setups.

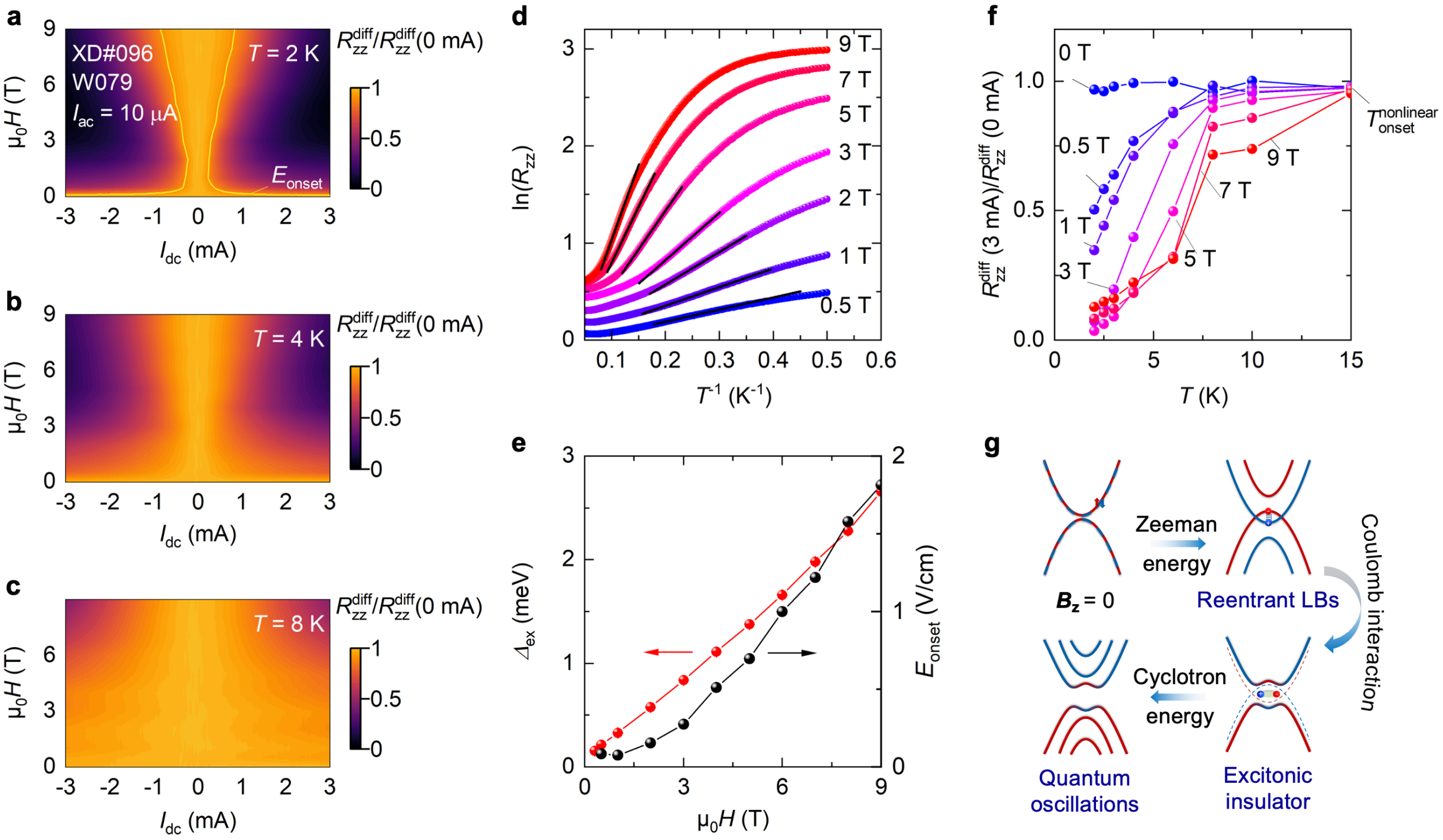

Fig. 2| **Signatures of a candidate field-induced excitonic insulating phase by interlayer nonlinear transport. a-c,** Normalized differential interlayer resistance $R_{zz}^{diff}$ versus dc bias and magnetic fields, measured at different temperatures. **d**, Activation fittings to interlayer resistance at different magnetic fields. **e**, Fitted excitonic gaps and onset electric fields versus magnetic fields. **f**, Temperature dependence of normalized differential resistance measured at fixed dc bias -3mA. **g,** The band structures along the interlayer direction, and formation of excitonic insulator and QOs tuned by external magnetic fields.

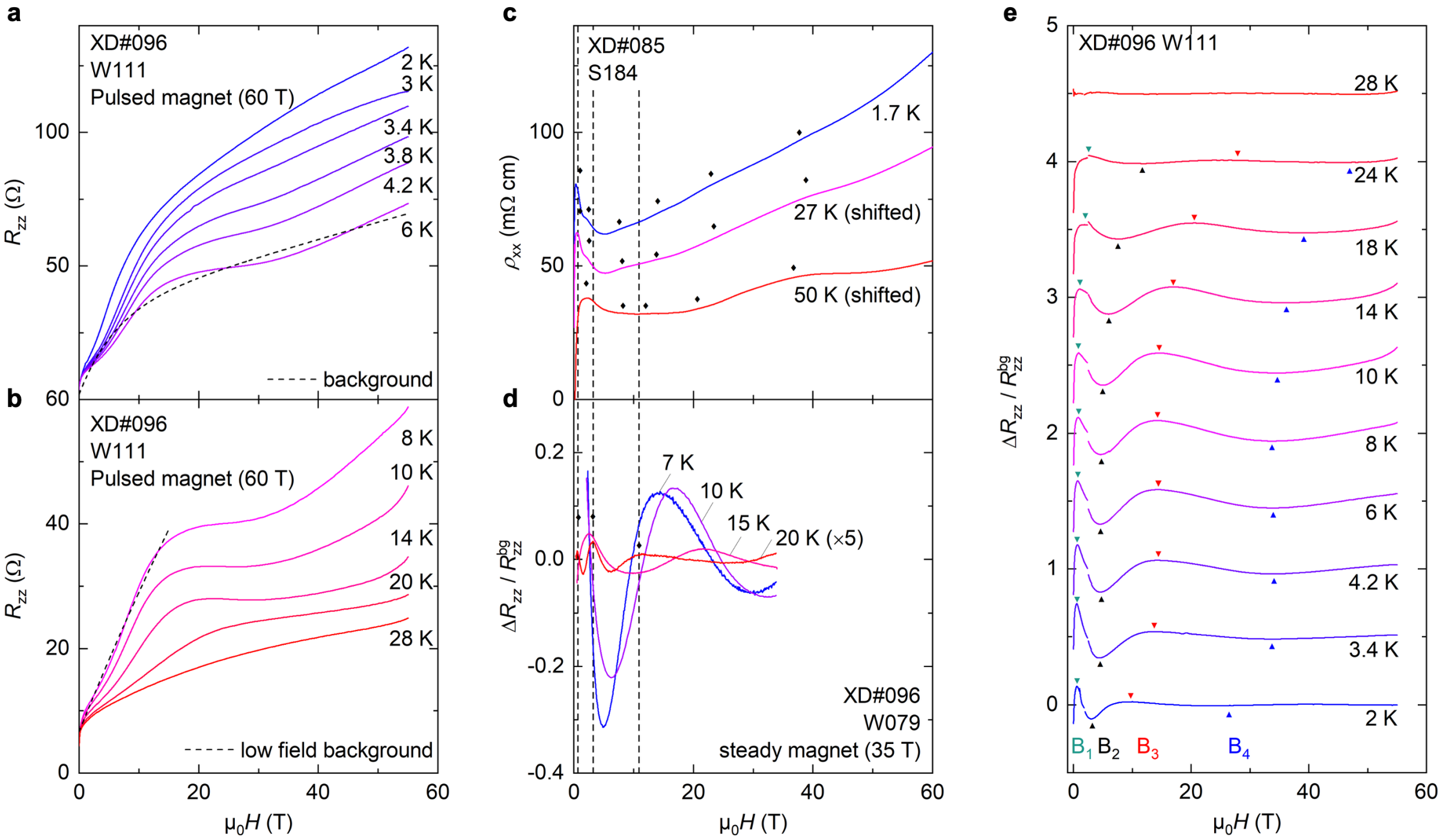

Fig. 3| **Interlayer QOs in the excitonic insulating phase. a & b,** Interlayer magnetoresistance $R_{zz}$ measured up to 55 T (pulsed magnet) within the excitonic insulating phase. The dashed line is the smoothed background; a separated background is adopted for low-field data to extract the low-field oscillation. **c,** In-plane magnetoresistance $\rho_{xx}$ measured up to 60 T, where three typical curves measured at different temperatures are vertically shifted for clarity. Oscillations are clearly observed up to 50 K and exhibit no abrupt temperature dependence. **d,** High-resolution interlayer magnetoresistance $R_{zz}$ measured up to 35 T (steady magnet) for showing the details of the observed QOs and reproducing the data measured in a pulsed magnet. The data at 20 K exhibit a pattern of oscillations the same as we observed in $\rho_{xx}$ as indicated by vertical dashed lines; however, giant amplitudes of the QOs with shifted positions of peaks and valleys suddenly grow out of the smooth background below 15 K. **e,** Interlayer QOs obtained by subtracting the respective backgrounds in the low- and high-field regions at each temperature. The two segments are combined into a single curve and vertically offset for clarity. B1, B2, B3 and B4 indicate the peaks and valleys of QOs.

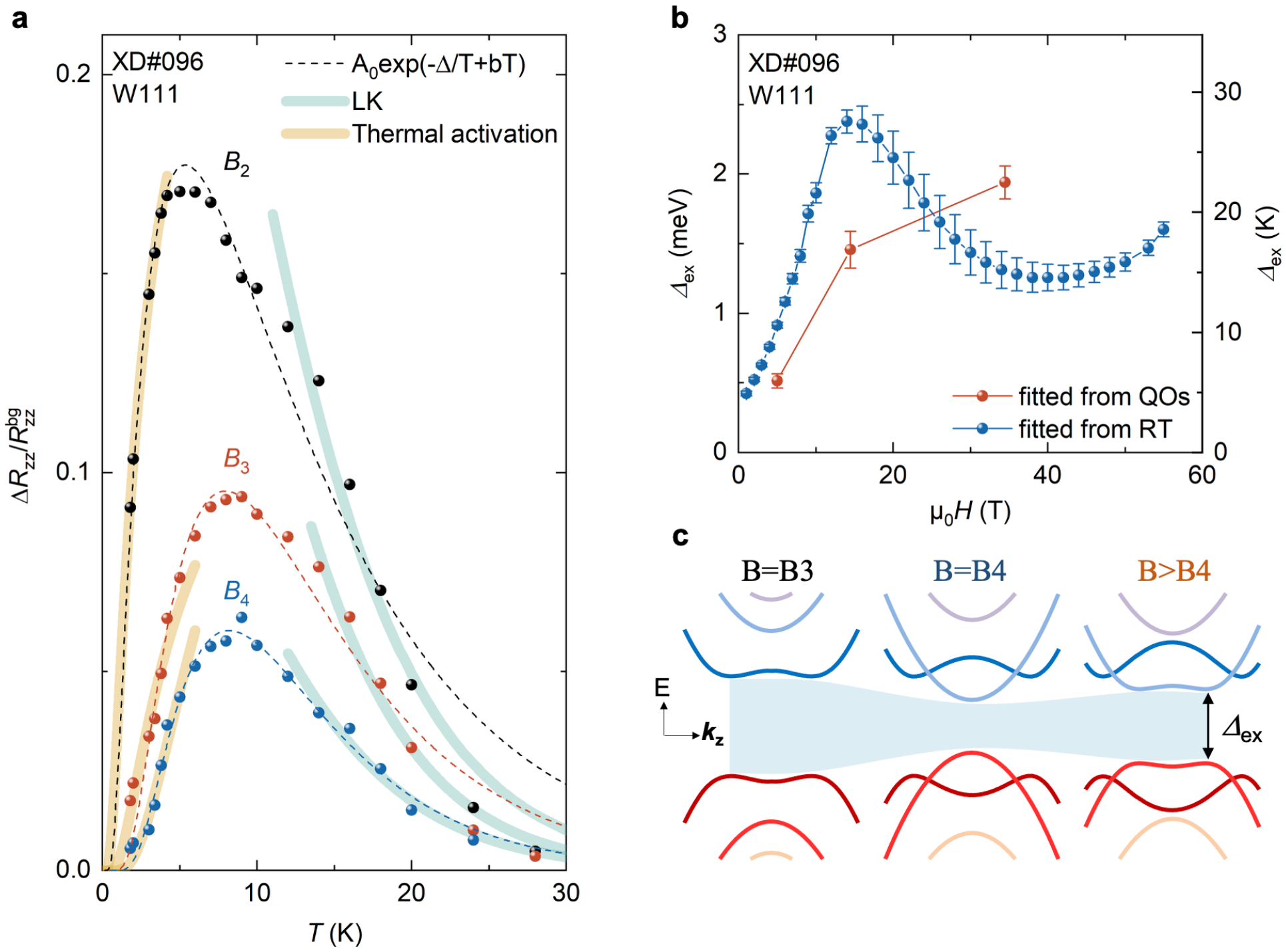

Fig. 4| **Anomalous L-K relation of the interlayer QOs and field-modulated excitonic gap. c,** Amplitudes of the QOs at B2, B3 and B4 are summarized and fitted by the modified L-K formula. **b,** Activation gap fitting from interlayer magnetoresistance $R_{zz}$ measured up to 55 T, together with gap values fitted from temperature-dependent amplitudes of the QOs. **c**. Schematic illustration of the evolution of the LBs along the interlayer direction $\boldsymbol{k}_z$ with increasing magnetic field. The shaded region illustrates the modulation of the excitonic gap $\Delta_{ex}$ caused by successive reentrant LBs and excitonic gapping.